\documentclass[10pt,letterpaper]{article}
\usepackage[margin=.75in]{geometry}
\usepackage[T1]{fontenc}
\usepackage{times} 
\usepackage{dblfloatfix}
\usepackage{amsmath,amssymb,graphicx,microtype}
\usepackage[font=small,labelfont={sf,bf},labelsep=period]{caption}
\usepackage{titlesec,fancyhdr}
\usepackage[super,sort&compress]{natbib}
\usepackage[hidelinks]{hyperref}
\usepackage[super,sort&compress]{natbib}
\usepackage[hidelinks]{hyperref}

\titleformat{\section}{\normalfont\sffamily\bfseries}{}{0pt}{}
\titleformat{\subsection}{\normalfont\sffamily\bfseries\small}{}{0pt}{}
\titlespacing*{\section}{0pt}{10pt}{4pt}
\titlespacing*{\subsection}{0pt}{7pt}{3pt}

\usepackage{xcolor}

\newcommand{\papertitle}{Simultaneous optical and homogeneous mechanical interrogation of multi-scale structure in complex fluids}

\newcommand{\paperauthors}{Sai Srivatsa Kumar Ganugapati\textsuperscript{1},
  George K. Herring\textsuperscript{2} and Laurel Kroo\textsuperscript{1}}
\newcommand{\paperaffiliations}{%
  \textsuperscript{1}Department of Polymer Science and Engineering, University of Massachusetts Amherst.
  \textsuperscript{2}Department of Electrical and Computer Engineering, University of Massachusetts Amherst.}
\newcommand{\preprintversion}{Version 1} 
\newcommand{\paperabstract}{Measuring the transient behavior of nanoscopic-mesoscopic structure under large deformations at high rate remains a significant challenge in complex fluids. Here we introduce an experimental method to probe the mutation of complex fluids via transmission imaging through a transparent, conical interface on a torsional rheometer in both bright-field and birefringence imaging modes, while measuring the (homogeneous) total principal stress response simultaneously. We demonstrate this experimental approach using a separated motor-transducer rheometer and demonstrate two key features of this rheo-optical instrument at high strain rates. First, we show how this instrument can be used to avoid mesoscale sample mutation in colloidal solutions at high strain rates (mitigating particle migration and mesoscale sample evolution that arise from gradients in rate-of-strain within the sample) to characterize particle-laden fluids homogeneously in shear. We compare this system to a parallel plate system and quantify the mesoscale structural evolution in both cases. Second, we demonstrate how this device can be used to quantitatively relate the optical response of polymeric solutions to the force response at different strain rates, to quantify nanoscopic, time-evolving conformational changes (coil-stretch) in semidilute polyisobutylene. This simultaneous birefringence imaging and force measurement can be used to generate calibration curves to understand how molecules in polymeric liquids orient and stretch under various steady and transient shear histories.}

\begin{document}
\twocolumn[{%
  \noindent{\sffamily\footnotesize\bfseries PREPRINT}\par
  \vspace{4pt}\hrule height .4pt\vspace{9pt}
  {\raggedright\normalfont\sffamily\bfseries
    \fontsize{17.28}{21}\selectfont\noindent\papertitle\par}
  \vspace{8pt}\hrule height .35pt\vspace{8pt}
  \noindent
  \begin{minipage}[t]{.27\textwidth}
    \vspace{0pt}\raggedright\sffamily\footnotesize
    \preprintversion
  \end{minipage}\hfill
  \begin{minipage}[t]{.69\textwidth}
    \vspace{0pt}\setlength{\parindent}{0pt}
    {\sffamily\bfseries\paperauthors\par}
    \vspace{5pt}
    {\sffamily\footnotesize\paperaffiliations\par}
    \vspace{7pt}
    \paperabstract\par
  \end{minipage}\par
  \vspace{14pt}
}]

\begin{figure}[ht!]
    \centering
    \includegraphics[width=0.95\linewidth]{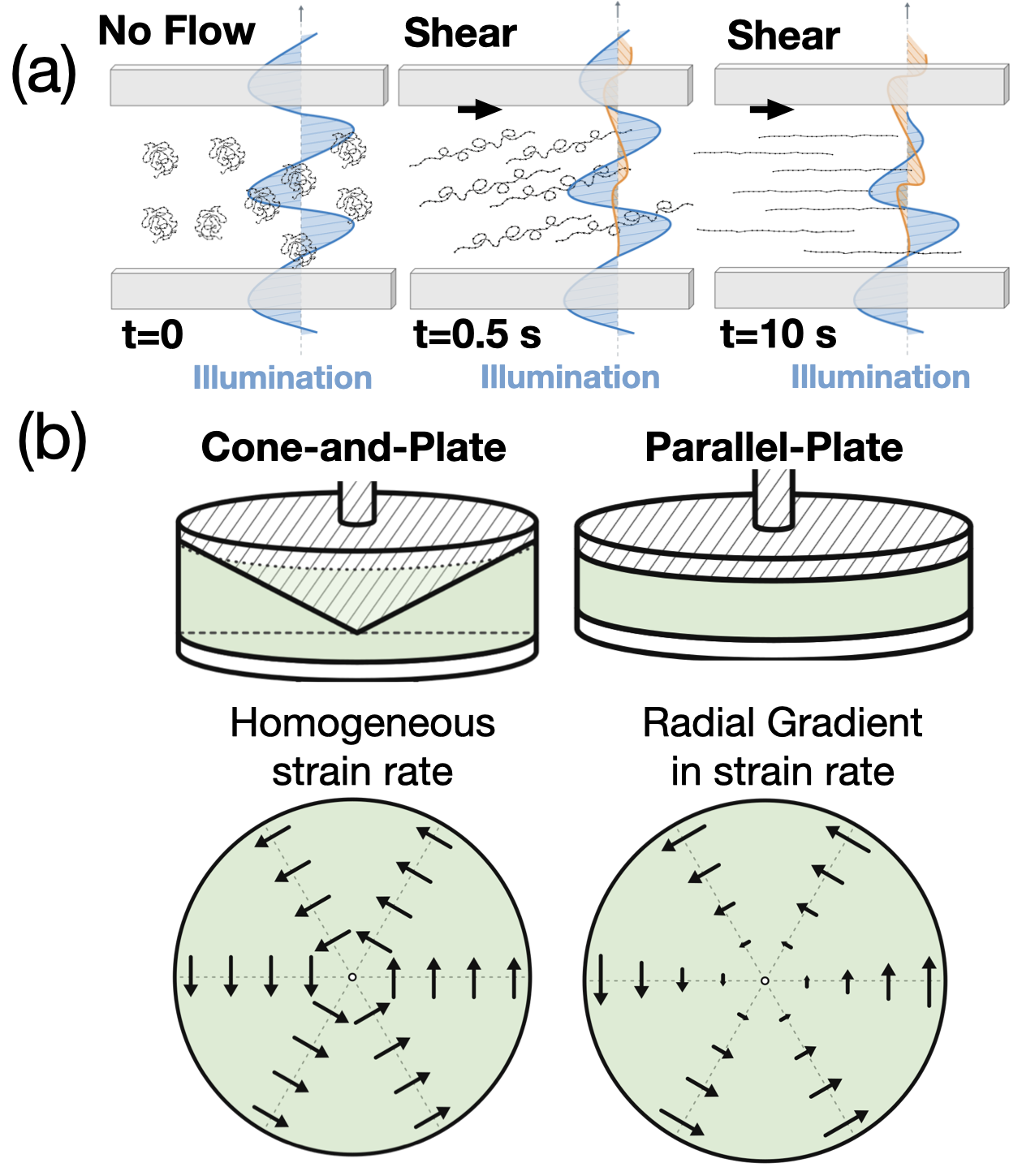}
    \caption{\textbf{The interaction between light and microstructure under flow} is shown, for an example where a polymer solution is depicted. Under quiescent flow conditions (a)i., polymeric liquids typically behave as isotropic materials (entropic coils), where the transmission (shown in blue) is similar in nature to an isotropic solid (the change in output is purely due to the change in bulk index of refraction). However, under sufficiently strong flow (a)ii.-iii. chains can both stretch and orient in time. This rotates the polarization of the incoming light (shown in orange), leading to an optical response that reflects properties of transient micro-structural features in flow. The stretching and the orientation of molecules is driven mechanically by the local strain rate of the flow. In traditional rheometers, (b) cone-and-plate fixtures allow for the same strain rate to be imposed on every material element throughout the volume of a sample. However in parallel-plate, a radial strain-rate gradient is introduced - so micro-structural evolution that is sensitive to strain-rate may result in a diversity of different states throughout the sample volume (i.e. variation in the extent of stretch or orientation angle in this specific case).}
    \label{fig:Fig1}
\end{figure}

\noindent Far-from-equilibrium complex fluids commonly  mutate under large strain and large strain-rate flow histories.\cite{mykhaylyk2010time,parisi2020shear} This mutation can occur because of rapid/transient shifts in microstructural state, for example, due to molecules in fluids breaking,\cite{willis2020going} associating,\cite{osaki1994shear} rapidly changing conformation (coil-stretch, shown in Fig. \ref{fig:Fig1}a),\cite{perkins1997single,schroeder2003observation} aggregating or reorienting.\cite{clasen2003rheo,parisi2020shear} These structural mutation events are notoriously difficult to observe experimentally because of the combination of extreme rate and minuscule scale -- nanoscopic structural features are common in polymer backbones, roughly in the range of 1-1000 nm\cite{latinwo2011model,li2013challenges,hemminger2017microscopic}; the rates necessary to trigger conformational changes in fiber spinning processing conditions easily can exceed $10$ s$^{-1}$.\cite{kikutani1999line,kikutani1989diameter} This class of material behaviors are outside the standard operational limits of traditional microscopy or microfluidics methods (because the structural features of interest are commonly below the diffraction limit,\cite{schroeder2018single} and high rates limit exposure times and lead to large pressures which challenge the viability of standard soft-lithography microfluidic-based approaches; requiring custom glass chips to reach these more extreme flow conditions).\cite{haward2023extensional,recktenwald2025large} And yet, flow-driven mutation of materials is a scientifically rich field -- ubiquitous in both nature and synthetic industrial processes. From natural examples spanning spider-silk spinning (\citet{kojic2006ex}) (\textit{Nephila clavipes}), the slime jets of velvet worms (\textit{Onychophora}, investigated by \citet{concha2015oscillation}) to many other organisms \cite{chen2021rapid, baer2019shear} -- to common synthetic industrial processing methods such as inkjet printing\cite{mcilroy2013modelling} and hot-drawing of polymer solutions and  melts\cite{buckley2011biaxial,nixon2017free}; these high-rate processing flows are central to the science of self-assembly and associative macromolecular dynamics.

To systematically address this gap in experimental techniques, we have developed a novel rheo-optical approach to simultaneously characterize the transient mechanical and optical response of complex fluids under extreme, volumetrically-homogeneous flow conditions. In addition to measuring standard mesoscopic structure in the sample (i.e. brightfield imaging) -- this approach can also be adapted to map the relationship between the stress response and the optical response in complex fluids outside of the linear regime -- a relationship known as the "stress-optic" law. Our new approach is a significant modification SIPLI rheo-optical methods -- most similar in spirit to the flow birefringence methods described in 1956 by \citet{philippoff1956flow} but involving \textit{simultaneous} imaging and force measurement (rather than sequential optical and force characterizations using different instruments). Our instrument uses polarized light and an analyzer on the camera sensor on a state-of-the-art strain controlled rheometer with cone-and-plate transmission imaging. This  modality enables the direct construction of calibration curves between the polarization response and force response of materials across scales, under extreme strain rates with no fitting parameters.  

\begin{figure*}[!t]
    \centering
    \includegraphics[width=1\linewidth]{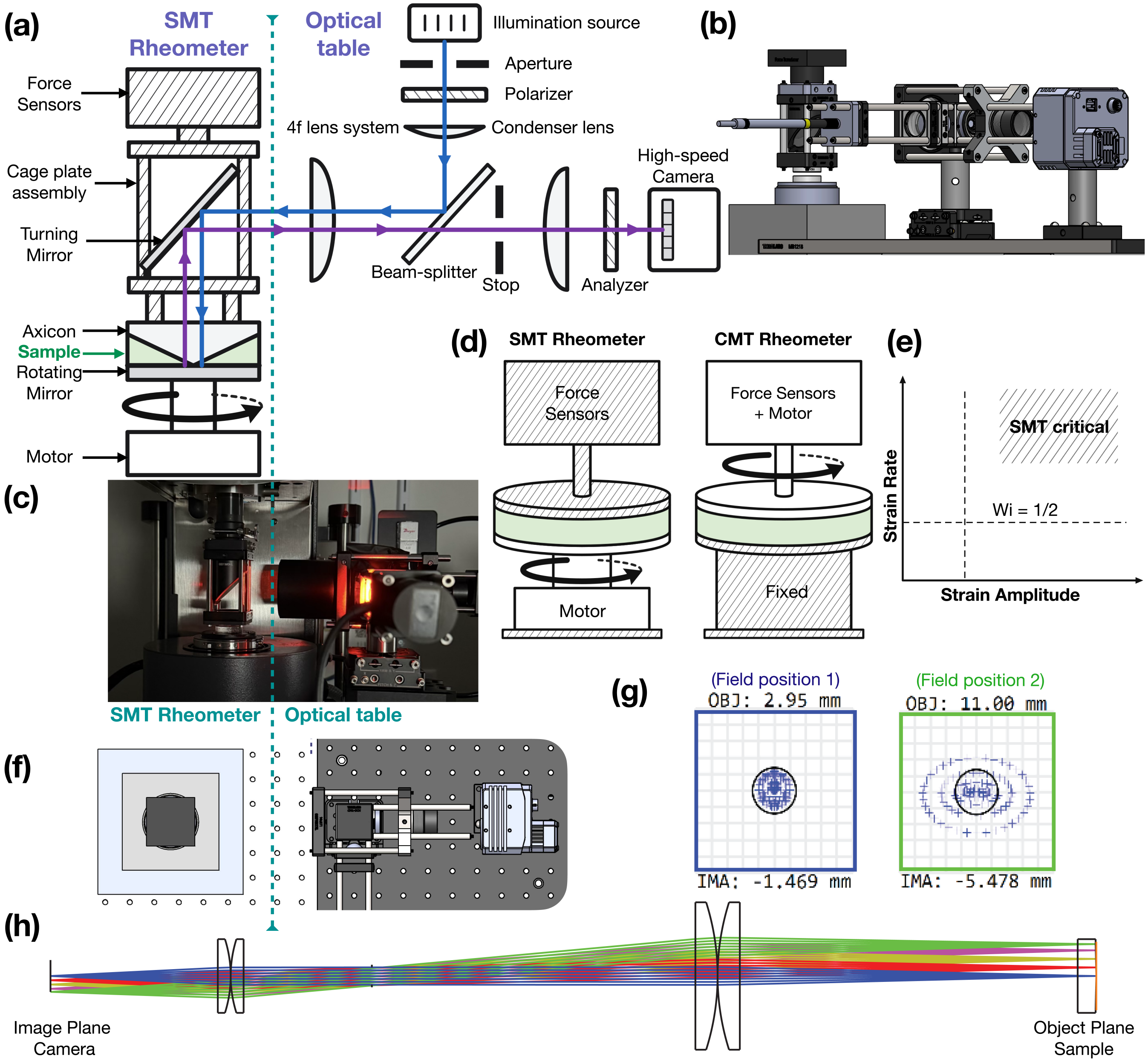}
    \caption{\textbf{Integration of full-field optical imaging on a separated motor–transducer rheometer for simultaneous rheo-optical characterization} (a) Schematic of the reflection-mode optical assembly integrated onto a separated motor–transducer (SMT) rheometer. The illumination path (blue) and imaging path (purple) are indicated here, illustrating optical access to the sample through the stationary upper geometry and reflection from the rotating mirrored bottom plate. The optical assembly incorporates a 4f imaging system, turning mirror, beam splitter, polarizer–analyzer arrangement and high-speed camera. (b) 3D CAD rendering of the integrated rheo-optical setup. (c) Photograph of the rheo-optical setup integrated on the ARES G2 rheometer. (d) Schematic illustration showing the separated motor transducer (SMT)  and combined motor transducer (CMT) rheometer architectures. In CMT, a single part imposes the deformation onto the sample and measures the mechanical response of the material, whereas in SMT, these functionalities are separated into two individuals parts which are mechanically connected only through the sample as shown. (e) A schematic model flow-regime map (also called pipkin diagram) to map the flow/deformation inputs imposed on a material. SMT architecture is particularly critical to probe the non-linear material response depicted in the dashed box. (f) Top-view 3D CAD rendering showing the spatial arrangement of optical elements on the rheometer and the optical table to integrate full-field optical imaging onto SMT rheometer (g) Simulated optical spot diagrams at two radial field positions of 2.95 and 11.00 mm using ANSYS Zemax OpticStudio. (h) Optical ray-tracing simulation of the 4f imaging system using ANSYS Zemax OpticStudio, illustrating light propagation from the sample plane to the camera sensor.\vspace{20pt}}
    \label{fig:Fig2}
\end{figure*}

\subsection*{Prior Art: Mechanical Characterization}
Previous efforts to measure the flow-induced stress in sub-micron structures have involved single molecule imaging-- principally, teathering of molecules to a sensor\cite{perkins1995stretching,kim2007multiplexed,king2018quantifying}, trapping molecules in stagnation points in planar microfluidic extensional flows\cite{perkins1997single,schroeder2003observation} and then measuring inlet/outlet pressures\cite{haward2012optimized,haward2023extensional,recktenwald2025large}, and most recently mechanophore approaches to directly read signal from florescence properties\cite{willis2020going,ouyang2025fret,yasunaga2026massively}.   However, these approaches all require precision instrumentation and molecule-to-molecule statistical variation can still lead to measurements that are not reflective of ensemble averages; an effect known as "molecular individualism". \cite{de1997molecular,perkins1997single,smith1998response}. Moreover, the vast majority of single-molecule imaging approaches are performed specifically on semi-flexible ultra-large molecular weight biopolymers (usually DNA)\cite{latinwo2011model,schroeder2018single}, as these molecules are large enough to visualize with modern microscopy methods, and easy to florescent tag. But many of these single-molecule imaging techniques are somewhat practically restricted to these materials involving (relatively) enormous macromolecular structures ($R_g \gtrsim 2$ $\mu m$). 

Most recently, \citet{mangesh2026unveiling} and \citet{corona2018probing} (in a collaboration between the Helgeson and Graham groups at UCSB and Wisconsin) have developed microfluidic four-roll mill methods with simultaneous scatting approaches (SAXS or SANS, respectively) to capture the microstructural evolution and also infer stress fields in complex fluids in inhomogeneous flows up to moderate rates.  
\\
A historical approach to this problem of correlating micro-structural response with mechanical response (that the rheo-optics community has employed since the late 1940s \cite{philippoff1956flow,adams1964cone}) has been to infer the magnitude of stresses along the direction of maximum tensile stress in the material by imposing an approximately homogeneous flow (i.e. a flow field where the strain rate is approximately uniform everywhere in the sample volume) and measure the stress response of the material in multiple directions (i.e. axial forces and torque on torsional rheometers).\cite{philippoff1956nature,clasen2003rheo,rubinstein2003polymer}   By measuring these forces on the boundaries in such experiments (and assuming the velocity field within the sample is known), it is possible to use these measurements to infer material properties that are informative of nanoscopic and molecular-scale processes that occur along the principal axis of microstructure \cite{accardo2018reversibly,marco2020linking,crowell2026leveraging}. Subsequently to rheological/mechanical characterization, bulk optical responses were typically collected (classically at steady states) on different specialized instruments to infer information about the microstructure and correlated with the mechanical response. 

In this work we have developed an instrument that simultaneously measures the optical and mechanical responses of materials in homogeneous flows -- designed specifically to allow for the optical characterization of transient behaviors at large strain rates and amplitudes (compatible with any arbitrary strain history). Our central design constraint of this instrument was imposing a homogeneous flow while optically imaging the sample -- which is accomplished in the traditional way: using a cone-and-plate with a small cone angle to geometrically correct for the radial strain rate gradient (as shown in Fig. \ref{fig:Fig1}b). This enables bulk force measurements at the boundaries to be representative of each material element in the sample. 




\subsection*{Prior Art: Optical Characterization}

Optical characterization of stress is a broad and well studied set of techniques that have been applied to a variety of solids and liquids. One of the most common methods for stress characterization is birefringent imaging using a polarimeter - a optical imaging system that interrogates a sample with a known polarization and looks for material induced changes to that polarization, as depicted in Fig. \ref{fig:Fig1}a. In materials such as glass and cast polymers, birefringence can be used to study both applied and residual stresses\cite{dix2021photoelastic, mulville1975interfacial}. In fluids, the stress is not a static applied force or trapped stress but rather a flow-induced birefringence. As a dilute polymer solution is sheared or elongated, the polymer coils can orient and stretch. The preferential orientation of the chain segments makes the average polarizability, and thus the refractive index, depend on direction\cite{smith1999single,cathey1990optical}. Characterization of the optical and mechanical properties of polymer melts and polymer solutions has a long history which dates back to at least the 1940s with Kuhn and Gr{\"u}n who gave an early molecular treatment of the connection between chain deformation and birefringence in rubberlike materials\cite{kuhn1942birefringence}. However, these early studies relied on multiple distinct instruments to study optical versus mechanical characteristics - inferring the relationship between the two sets of properties instead of directly observing it.

In the stress--optical regime, the birefringence \(\Delta n=n_1-n_2\) is proportional to the corresponding difference in polymeric stresses~\cite{lodge1956network}. The stress--optical law gives
\begin{equation}
  \Delta n = C(\sigma_1-\sigma_2),
  \label{eq:stress_optic_law}
\end{equation}
where \(n_1\) and \(n_2\) are the refractive indices along the two transverse optical axes, \(\sigma_1\) and \(\sigma_2\) are the corresponding principal values of the polymeric stress projected into the transverse plane, and \(C\) is the stress--optical coefficient. This relation has been studied in polymer melts, concentrated solutions, and dilute solutions~\cite{kornfield1990stress,zebrowski1985rheo,suzuki1986viscoelastic}. This stress optic law has been broadly verified for polymer solutions~\cite{takahashi1996stress} at moderate flow rates, but departure from the linear relation have been measured in strong extensional flows~\cite{rothstein2002stress}.

For a single pass through the sample with uniform birefringence along the light path, the phase retardation, $\delta$, is $(2\pi h\Delta n/\lambda)$~\cite{ramesh2021basics}. Substituting the stress--optical law gives
\begin{equation}
      \delta = \frac{2\pi h C}{\lambda}(\sigma_1-\sigma_2),
      \label{eq:retardance}
\end{equation}
where \(h\) is the local thickness of the sample along the light path and \(\lambda\) is the illumination wavelength. In a birefringence imaging system, with linearly polarized monochromatic illumination and a linear analyzer~\cite{jones1941calculus,ramesh2021basics}, the normalized transmitted intensity across the field of view in a torsional rheometer forms the classic maltese-cross pattern:
\begin{equation}
  \frac{I}{I_0} = \sin^2(2\phi)\sin^2\left(\frac{\delta}{2}\right),
  \label{eq:Ideal Intensity}
\end{equation}
where \(I_0\) is the incident illumination intensity and \(\phi\) is the angle between the input polarization and the local axis of principle stress~\cite[Eq.~(5)]{mykhaylyk2016sipli}.
Additionally, in the case of dilute and semi-dilute polymer solutions, the retardance $(\delta)$ introduced due to the anisotropy of the stretched polymer chains is extremely weak. In these weak retardance limits, $\sin^2(\delta/2)$ can be approximated as $(\delta/2)^2$. Substituting the weak retardance limit into Equation ~\eqref{eq:Ideal Intensity} gives
\begin{equation}
    \frac{I}{I_0} =\sin^2{2\phi}\left(\frac{\delta}{2}\right)^2
\end{equation}

In rotational shear, this pattern arises because the local axis of principle stress lies tangent to the rotation when viewed along the rotational axis. The birefringence in this view nominally corresponds to the difference between the tangential and radial stresses~\cite[Sec.~2.1]{oba2018waveplate}. The factor \(\sin^2(2\phi)\) goes to zero along the two axes where the optical birefringent axes align with the polarizer or analyzer, producing the four dark arms of the Maltese cross~\cite[Fig.~3]{mykhaylyk2016sipli}. 

A variety of methods and instruments have been developed over the last 80 years in this field to characterize the coupled optical and mechanical properties of polymers and polymer solutions~\cite{mykhaylyk2010imaging,mykhaylyk2016sipli,lopezalvarez2025relaxation}. These combined instruments have historically faced significant challenges with precision due to compromises between the need for small amplitude force sensing, high shear rates (associated with high rotational speeds), and high sensitivity optical imaging along the rotational axis. The simplest compromise is to use a Combined Motor Transducer (CMT) rheometer, which uses a single assembly to both apply shear and sense resulting normal and torsional forces from a single side of the fluid as implemented in the Anton-Paar RheoIris~\cite{antonpaarRheoIris,araida2025rheoiris}. This arrangement allows for easy optical access for imaging the fluid sample but limits both the maximum rotational velocity (and associated shear rate) and the relative sensitivity of the force transducers. The optimal configuration for characterizing shear induced mechanical and optical responses is when the entire fluid sample is undergoing uniform shear. Since rotational shear results in a higher velocity further from the center of rotation, a cone and plate attachment is often used in conventional shear rheology to apply a uniform shear field. However, the inclusion of a conical surface makes the optical system more complicated. So, the majority of approaches instead use a parallel plate attachment which results in a non-uniform shear rate with a non-uniform force response and a non-uniform optical response. Some attempts have been made to use a cone attachment with either a reflective cone, which has resulted in vignetting, or a partially transparent conical surface, which has previously resulted in diminished image quality and partial occlusion of the sample~\cite{asada1978rheooptical, oba2016imaging,oba2018waveplate}. To our knowledge, the present work is the first report of full-field polarized-light imaging in transmission through a transparent cone during cone-and-plate shear on an SMT rheometer.

\begin{figure*}[!t]
    \centering
    \includegraphics[width=1\linewidth]{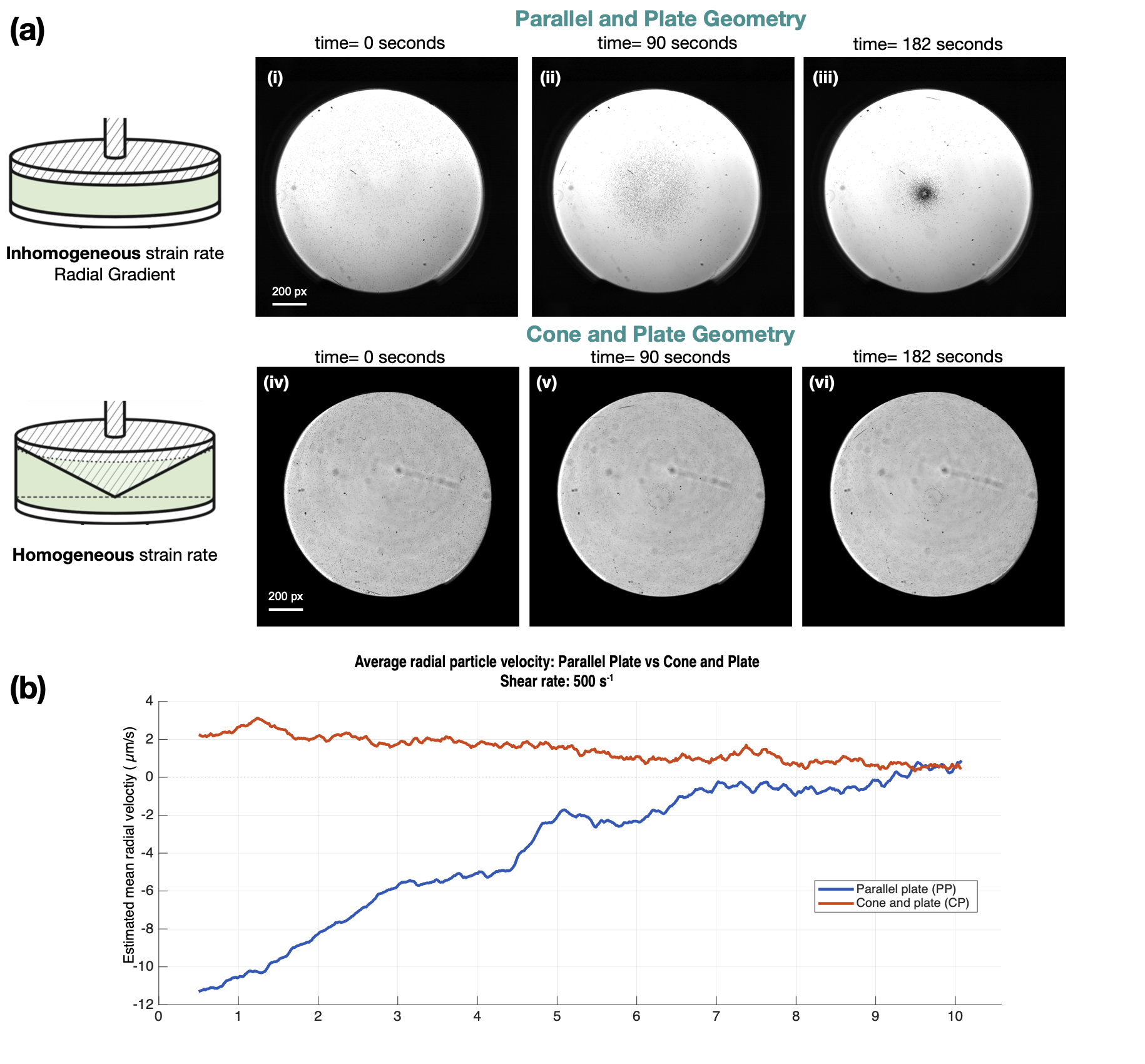}
    \caption{\textbf{Influence of flow geometry on fluid's microstructure under shear flow} is shown, for a colloidal suspension of $0.5 wt$\% 20 $\mu m$ polystyrene beads in Newtonian fluid (3 parts of Glycerol and 1 part of water by weight). The colloidal suspension was subjected to a strain rate of 500$s^{-1}$  for a duration of 180 seconds under the two geometries and the temporal changes of particles were recorded under different geometries. At the start of the experiment (corresponding to t=0 sec) a(i),(iv), polystyrene tracer beads appear to be homogeneously dispersed in the Newtonian fluid in both the geometries. Upon the start of the flow, due to the inhomogeneous shear rate (radial strain gradient) imposed by the parallel plate geometry, the tracer beads start progressively migrating away from regions of higher strain rates as shown in (a)(ii)(iii). Conversely due to the homogeneous shear rate imposed by the cone and plate geometry on the colloidal suspension, the suspension exhibits substantially less radial redistribution of tracer beads over the same experimental duration, (a)(v)(vi). (b) The radial distribution of particles was analyzed through particle-tracking for estimating the mean radial velocity for both the geometries, (blue for PP) and (orange for CP). Negative and positive radial velocities indicate the inward and outward particle motion respectively.}
    \label{fig:Fig3}
\end{figure*}

\section*{Instrument Design}
The instrument we have constructed  (Fig \ref{fig:Fig2}a) comprises a strain-controlled rheometer attached to a brightfield crossed-polarizer imaging system. 
In order to measure the birefringent and structural characteristics of the sample, an illumination source \footnote{LED, halogen lamp and HeNe laser configurations have been used to investigate wavelength specificity of certain imaging modalities} is spatially filtered using an aperture before being collimated, polarized, and focused into the optical path. Since the fluid sample is mounted on a mirrored base plate, the optical system is configured as a reflection mode imaging system, with the illumination path and imaging path sharing the objective lens and being coupled together via a beam splitter. The optical system is designed as a semi-4-f telecentric imaging system with integrated illumination to provide brightfield, transmission mode imaging of the fluid which is mounted on a reflective planar base. The main optical assembly (Fig. \ref{fig:Fig2}b) is mounted on an optics table adjacent to a TA instruments ARES G2 rheometer. The illumination beam is steered (via a beamsplitter and 4f system) into the region above the sample. A 45 degree turning mirror is mounted inside a custom-built rheometer cage-plate attachment, fixed to the immobile force transducers. At the base of this attachment is a 25.4mm diameter transparent glass cone (ThorLabs, part number AX251). This stationary upper surface acts both as the imaging path and as a mechanical boundary in the system to apply homogeneous shear (as shown in the picture in Fig. \ref{fig:Fig2}c)\cite{kroo2026patent}. Below the sample is a mirror that is rigidly attached to the rheometer's direct-drive motor stage. This bottom plate has sophisticated, precision feedback control for accurate positional and rate control as input by the software TRIOS. 

This class of rheometers are called separated-motor-transducer rheometers (SMT). The concept of SMT (shown on the left in Fig. \ref{fig:Fig2}d) is that there is mechanical isolation between the part of the instrument that measures forces (axial and torque sensors) and the actuation/drive motor. In the case of the ARES series (TA instruments/Waters), the force sensors are attached to the top of the sample (stationary), and the motor is on a separate stage below the sample. This is in contrast to the more economical and common "combined-motor-transducer" rheometer (shown in Fig. \ref{fig:Fig2}d on the right), where the force sensors and motor are all attached to the upper part of the rheometer. In CMT rheometers, careful calibrations in software typically correct for error that arises from bearing friction, geometry inertia, and various other corrections. These CMT methods are necessary because the sensors are mounted to the same stage as the actuators. These CMT corrections become critical with higher strain rate and are approximations that are robust for characterization of materials in the linear regime and into typical ranges for the non-linear regime. However, at both high strain rate and high amplitudes (Pipkin diagram shown in Fig. \ref{fig:Fig2}e), SMT rheometers become critical for accurate characterization of the stresses. 

The engineering design challenge with SMT is how to incorporate an optical system given the mechanical constraints. CMT rheometers have been popular platforms for rheo-optical systems because they have an immobile bottom plate (not attached to either a motor or force sensors) that can be easily adapted for interfacing an optical path with a sample\cite{laeuger1995melt,wheeler1998time,dutta2013development,mykhaylyk2016applications,parisi2020shear}. An SMT rheometer is typically capable of reaching higher shear rates with a better signal to noise ratio in force transduction. This is a simple byproduct of the SMT rheometer being mechanically simpler since one side of the sample assembly can be dedicated to sensing forces transmitted through the fluid while the other side of the sample need only supply a precise and reliable rotational input to the sample. A CMT rheometer must compromise since the same assembly must handle both force actuation and sensing, which is why in this work (centered on high rates) we have used an SMT rheometer. Force transducers in both CMT and SMT deform somewhat as rotational and translational forces are applied, but this effect was mitigated by both the design of our optical system and setting the ARES G2 TA Waters Rheometer to Force Rebalance Transducer mode - this holds the transducer more stable than the standard "spring" transducer mode.

Most rheo-optical systems also use a parallel plate configuration because optical sample characterization needs to occur using transmission mode imaging. It was thought that a cone and plate configuration would introduce too much optical aberration based on the assumption of a reflective cone surface and transparent planar surface. As mentioned previously, the drawback of using a parallel plate configuration is that the parallel plates apply a non-uniform strain rate across the sample (since the plate has a larger local strain rate, $\dot{\gamma}(t)$ in s$^{-1}$, at the rim than at the center of the sample, and the sample height is constant. A cone and plate topology applies uniform shear, since the thickness of the fluid is configured to be linearly proportional to the relative velocity between the top and bottom plates at all points (ie. proportional to r, forming a standard cone). 

The optical aberration of a reflective optical cone is a result of the law of reflection. If the illumination light was collimated, then it would be diverging at twice the angle of the cone after reflecting off of a conical surface. This effect is independent of the index of the fluid being imaged. However, by reversing that assumption and using a transparent cone, which is a standard optical component, an axicon, we can show that the induced angular shift from the conical element shrinks from $2\theta$ to approximately $\frac{n_2}{n_1}\theta$, where $n_1$ is the index of the glass cone and $n_2$ is the index of the fluid. This lower level of aberration, that scales in proportion to the difference in index results in a smaller point spread function as seen in Fig. \ref{fig:Fig2}g-h. Most dilute polymer solutions have an index of refraction between 1.3 and 1.6 while the index of UV Fused Silica, from which the axicon is made, is 1.46. Furthermore, to optically compensate for the reflective cone, the optical system needs to be somewhat hyper-telecentric. With a transparent cone, the refraction angle from the conical surface can be partially corrected for by shortening the distance from the stop plane to front lens element to make the system sub-telecentric. Using these optical design methods, the aberrations from the presence of the cone in the optical system are minimal -- indeed, nearly unobservable.  

This non-trivial optomechanical instrument design allows for precision multi-modal measurement of both the mechanical response (in two separate directions) and the optical response of complex fluids at high strain rates and amplitudes -- in arbitrarily complex flow histories. 

\begin{figure*}[!t]
    \centering
    \includegraphics[width=1\linewidth]{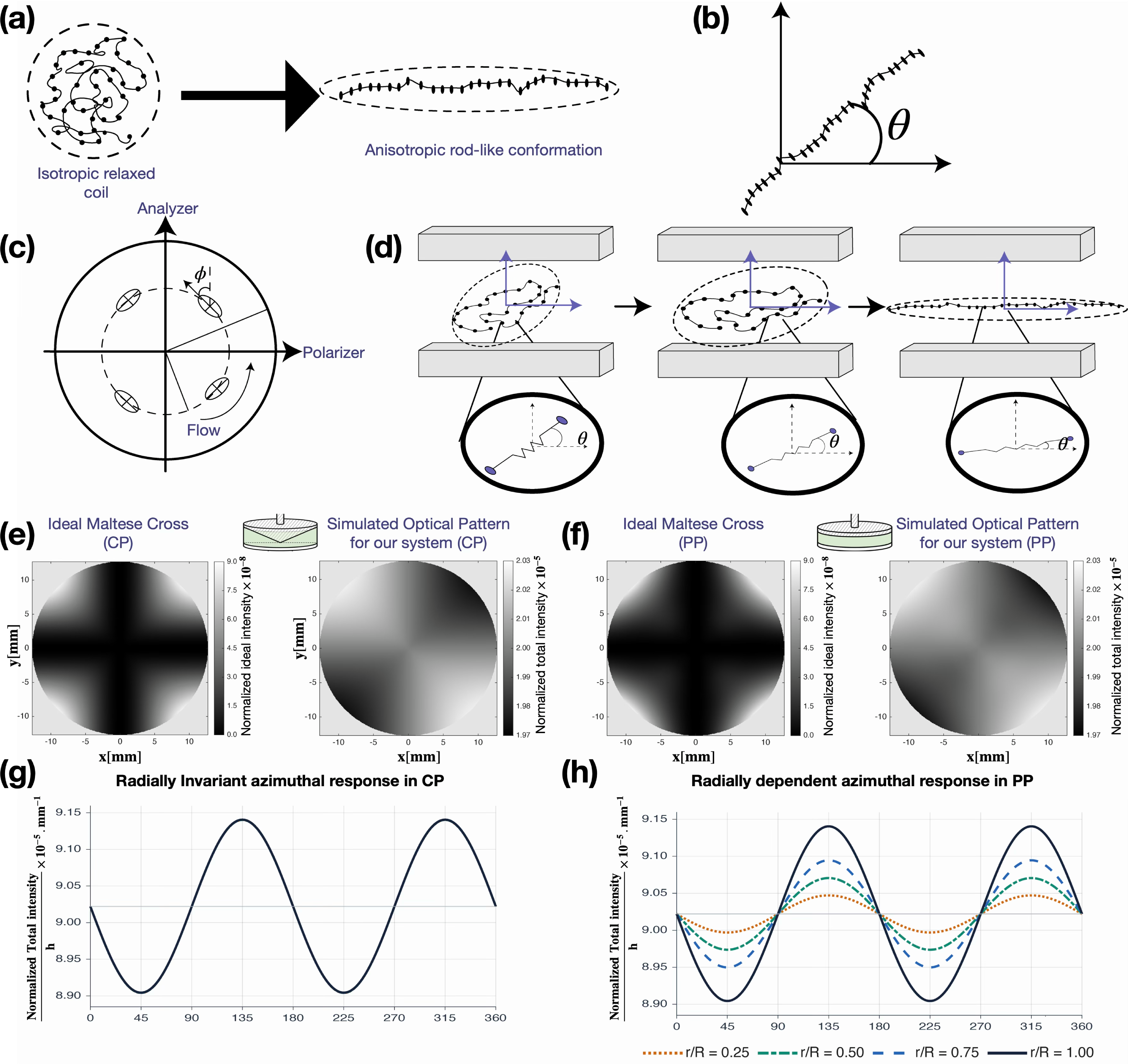}
    \caption{\textbf{Molecular origins and predicted optical signatures of shear-induced polymer anisotropy in different geometries.} In a relaxed state, polymer coils can be considered be an optically isotropic relaxed coil (constant refractive index). When subjected to flow, the coil undergoes deformation (stretching and orientation) changing  the conformation and resulting in optical anisotropy. This phenomenon is called flow induced-birefringence. (a) Schematic illustration of the transition of a polymer coil from a relaxed, optical isotropic coil to a stretched, optically anisotropic rod-like object under flow (b) An illustration representing  characteristic orientation angle of a polymer's principal axis in the shear plane. (c) $\phi$ represents the angle between the spatial orientation of the principle axis in rotational flow field and incoming polarized optical field. (d) A schematic illustration of the shear profile showing progressive stretching of polymer coils and evolution of orientation angle ($\theta$) due to alignment under increasing shear/deformation. The shear-induced birefringence results in a Maltese Cross Pattern when the sample is placed between crossed polarizers setup. (e)(f) Comparison of ideal four-lobed Maltese cross pattern and simulated optical response of our reflection-mode imaging system is introduced in Figure.~\ref{fig:Fig2}  for a cone-and-plate and parallel-plate geometry respectively. The optical simulations incorporate an interference model to account for the polarization effects by the beam splitter. (g)(h) Predicted azimuthal variation of the height normalized intensity for CP and PP geometries, respectively. Cone-and-plate geometry exhibits a radially invariant azimuthal response. The azimuthal response in a parallel-plate geometry is radially dependent at normalized radial positions $r/R=0.25,0.5.0.75,1$ where $R$ is the sample radius.\vspace{20pt}}
      \label{fig:Fig4}
\end{figure*}

\section*{Results}
\subsection*{Control over Particle Migration and macroscopic sample mutation in Bright-field Imaging} 
Bright-field imaging is widely used for microscopy and imaging techniques, owing to its versatility, accessibility and simplicity in providing clear images of the specimen. Integration of such an imaging technique on a rheometer enables measurement of macroscopic rheological behavior and visualization of deformation induced micro-structural changes. Previous studies have successfully integrated bright field imaging with rheological measurements but mainly limited to parallel-plate geometry \cite{villa2022quantitative,kalafatakis2026shearview}. However, the introduction of a radial strain gradient by the parallel plate geometry subjects different regions of the sample to have nonuniform deformation histories, making it extremely challenging to truly relate micro-structural and macroscopic bulk material response. Additionally, the existent rheo-optical systems fail to explore the higher strain regimes. Based on these considerations, our design involves the integration of cone-and-plate geometry through a transparent conical lens (axicon) onto a SMT rheometer. The axicon serves both as a rheometric fixture and an optical element to enable bright-field imaging via cone-and-plate geometry. The conical surface of the axicon helps in imposing homogeneous deformation and the optical transparency of the lens enables in visualization of micro-structural changes in the sample. 
Interrogation of micro-structural changes of the sample becomes especially valuable in particulate suspensions, where sample mutation can occur at high strain rates. These changes can lead to altering of local composition of sample and consequently influence measured rheological response. Previous investigations have used nuclear magnetic resonance imaging and other optical techniques to characterize the evolution of concentration profiles during rheological testing \cite{chow1994shear,merhi2005particle}. We demonstrate the bright-field imaging capabilities of our instrument and importance of geometry for rheometric measurements during shear, by using particle redistribution as a model phenomenon. 
We subjected a suspension of 20$\mu{m}$ polystyrene (PS) micro-particles well-dispersed in a Newtonian fluid mixture of glycerol-water to a steady shear at a shear rate of 500 $s^{-1}$ in both parallel-plate and cone-and-plate geometries (Figure~\ref{fig:Fig3}a). At the onset of shear, particles are evenly distributed throughout the sample in both the geometries. As the shear continues, PS beads in PP progressively start moving radially inwards, where the strain rates is lower, shown in (Figure~\ref{fig:Fig3}a,(i-iii)). However, we see substantially less radial migration in the CP over the same observation period (Figure~\ref{fig:Fig3}a,(iv-vi)). Quantitative evaluation of the estimated mean radial particle velocities reveal noticeable inward motion of particles in PP geometry, reaching approximately -11$\mu{m}~s^{-1}$, while mean radial velocity observed in CP was under 2 $\mu{m}~s^{-1}$ (Figure~\ref{fig:Fig3}b). These results highlight the influence of rheometric geometries on macroscopic sample mutations and demonstrate the utility of a simultaneous bright-field imaging  for studying micro-structural changes that can influence bulk rheological measurements. 

\subsection{Birefringence results in steady shear}
In polymeric fluids, flow-induced deformation and preferential orientations with the flow give rise to optical anisotropy \cite{janeschitz1983polymer,mykhaylyk2016applications}. At rest, a polymer coil is optically isotropic with constant refractive indices in all directions. However, under flow, the coil undergoes stretching and orientation effects relative to the direction of flow, changing the shape of the material element as depicted in Fig. ~\ref{fig:Fig4}a. When viewed along the light's propagation, orientation of the sample's principal optical axis in the rotational flow field with respect to the incoming polarized light is regarded as $\phi$, Fig. ~\ref{fig:Fig4}c. At the same time in the shear plane, the angle enveloped by the principal axis of tensile stress in the material is given by $\theta$. During the course of the shear, the polymer coil undergoes progressive stretching/elongation and orientation $(\theta)$ represented in Fig. ~\ref{fig:Fig4}d. Interaction of light with these shear-induced anisotropic structures gives rise to the classical Maltese cross pattern (eq~\eqref{eq:Ideal Intensity}). The rheometric geometry governs the spatial distribution of deformation, thereby influencing the development of shear-induced anisotropic structures and the associated stress field. Stress experienced by the sample at an arbitrary radial position, $\sigma(r)$ is constant in a cone-and- plate geometry due the shear rate being homogeneous. However, the height of the sample in this geometry changes radially and is related as $h(r)=rtan\alpha$, where $\alpha$ is the cone angle. At small cone angles $(1^\circ-5^\circ)$, per small angle approximation, the height of the sample becomes $h(r)=r\alpha$. Plugging these parameters into eq~\eqref{eq:pi_retardance} gives $\delta_{CP}=\frac{4\pi\Delta{n}h(r)}{\lambda}$, which is the retardation induced by the sample in cone-and-plate geometry. On the other hand, in a parallel-plate geometry the height of sample is constant but $\sigma(r)$ is not, due to presence of radial strain gradient. This results in $\delta_{PP}=\frac{4\pi\Delta{n(r)}h}{\lambda}$, which is the retardation induced by the sample in parallel-plate geometry. However, the presence of a beam splitter in our rheo-optical setup, introduces a reflection and transmission bias depending on polarization incident onto the beam splitter \cite{chen2018removing}. This gives rise to a parasitic polarization effect which interferes with the polarization changes attributed to the sample anisotropy. Simulation results of the idealized Maltese cross pattern using eq~\eqref{eq:Ideal Intensity} (details outlined in appendix) and the optical pattern we observe(~\ref{sec:parasitic_interference} with our instrument are shown in Fig. ~\ref{fig:Fig4}(e,f) for cone-and-plate and parallel-plate geometries. To further elucidate the influence of the rheometric geometry on the simulated optical patterns, we examine the azimuthal variation of the interference intensity normalized by the local sample thickness at different radial positions. In the CP geometry, the normalized intensity profiles collapse onto a single curve, showing radial uniformity of the imposed shear rate Fig. ~\ref{fig:Fig4}(g). Conversely, the PP geometry exhibits a progressive increase in amplitude with radial position owing to the radial shear-rate gradient, while retaining the same azimuthal periodicity as depicted in Fig. ~\ref{fig:Fig4}(h).

\begin{figure*}[!t]
    \centering
    \includegraphics[width=1\linewidth]{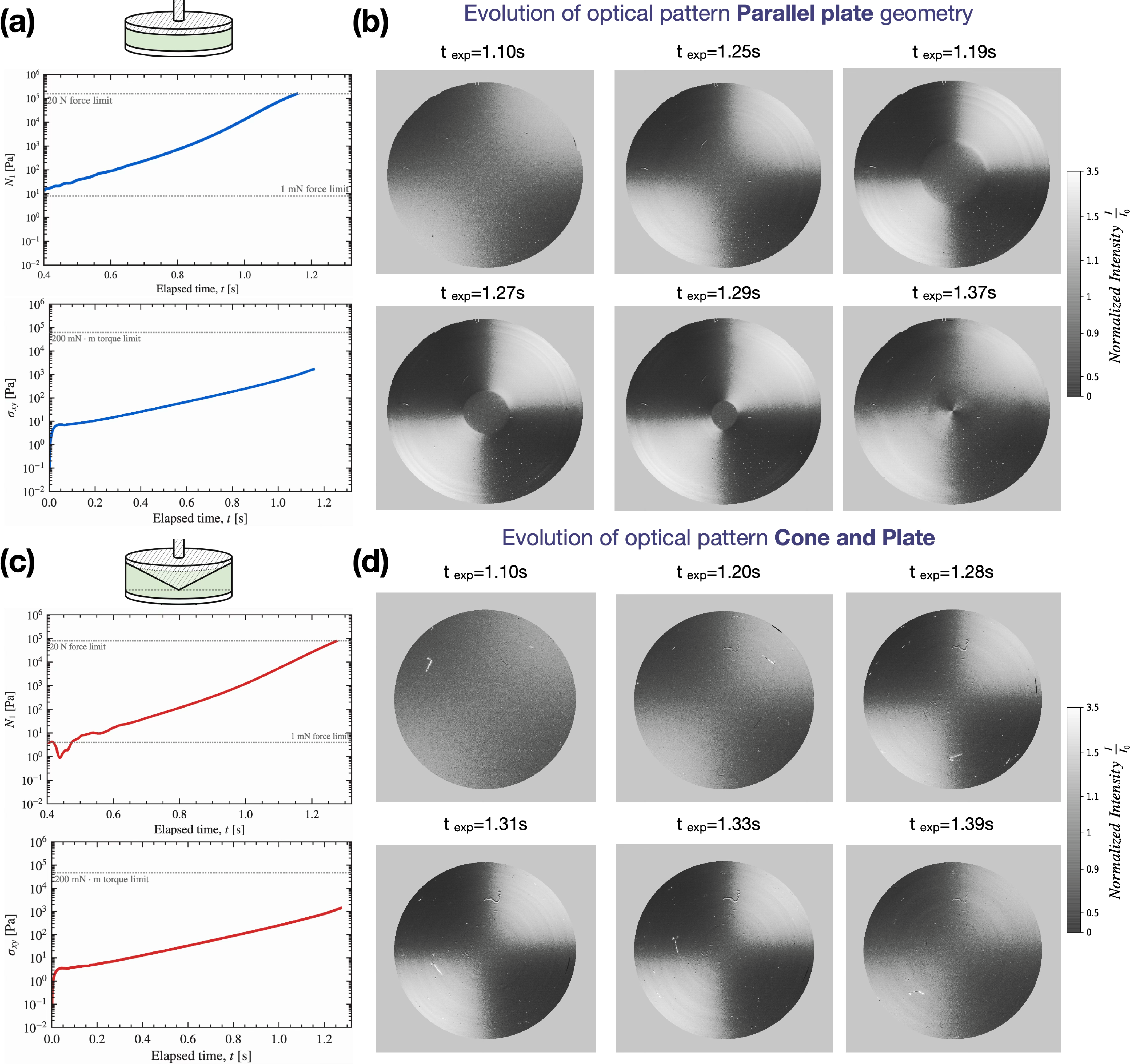}
    \caption{\textbf{Simultaneous rheological and micro-structural characterization of a polymer solution in transient non-linear regimes.} A semi dilute polymer solution consisting of 0.3~wt\% polyisobutylene (PIB) dissolved in mineral oil was subjected to an exponential shear protocol to probe large strain regimes on an ARES-G2 SMT rheometer. A transient waveform $\gamma =2\sinh{5t}$  was used to impose non-linear deformations under  parallel-plate and cone-and-plate geometries, with a PP gap height 425 $\mu m$  and cone with $1^\circ$ cone angle respectively.  (a), (c) shows the first normal stress difference ($N_1$) and the shear stress exerted ($\sigma_{xy})$ by PIB solution in the parallel-plate geometry and cone and plate geometry respectively. Dashed lines showing the instrument's limit lines. (b),(d) Time resolved evolution of the flow-induced optical patterns in PP and CP geometries, respectively. The optical pattern has a non-uniform spatial evolution in PP due to radial strain gradient (starts from the edge and propagates inwards), whereas CP imposes homogeneous strain rate demonstrating the uniform evolution of optical pattern. The color bars represent normalized intensity $I/I_0$ where $I_0$ represents the initial intensity. }
    \label{fig:Fig5}
\end{figure*}

\subsection{Birefringence results in transient shear}
Recent progress in the field of non-linear rheology has demonstrated transient shear methods such as exponential shear \cite{doshi1987exponential} and related techniques\cite{peng2026meows} are capable of imposing precisely-controlled effective planar extensional Hencky strain rates ($\dot{\varepsilon}$), along the direction of principal tensile stress in dilute and semi-dilute  polymer solutions. 
On strain controlled rheometers, the exponential shear strain waveform is given by:
\begin{equation}
    \gamma(t) = 2 \sinh(\alpha t)
    \label{eq:ES}
\end{equation}
where $\alpha$ is a prescribed constant that sets the strength of the flow. Notably, recent work by \citet{kroo2025unifying} and \citet{peng2026meows} has shown that this waveform approximates a steady planar extensional flow when the product of $\alpha$ and the relaxation time (i.e. the Weissenberg number, Wi $=\alpha \tau $) is $\gtrsim 5$. However, at low to moderate Wi between $\frac{1}{2} \gtrsim \textrm{Wi} \gtrsim5$, these flows are kinematically equivalent to an unsteady planar extensional flow along the axis of principal tensile stress, but still hypothesized to be sufficient in flow strength to uncoil polymers (known as the "strong flow" regime).

Utilizing this transient flow technique at an intermediate $\textrm{Wi} = 3.55$ (unsteady planar extensional mimic), we examine the optical response of a polymer solution of Polyisobutylene in this instrument as a function of time. 

To illustrate how important the transparent cone configuration is for the study of nanoscopic polymer conformation studies, Fig. \ref{fig:Fig5}b and d compare the raw data from exponential shear histories in parallel plate versus cone-and-plate configurations, respectively. In a parallel plate geometry (Fig \ref{fig:Fig5}a-b), the two-fold pattern described in the previous section emerges first at the rim of the geometry where the shear rate is highest and then propagates inward. Simultaneously, the bulk normal stress differences and shear stresses are measured on the rheometer. This evidence clearly demonstrates that in transient flows, at any given instant in time, the polymer solution has an inhomogeneous material response in parallel-plate optical rheometry configurations (Fig. \ref{fig:Fig1}b). This is problematic because the evolving axial response measured (technically $N_1-N_2$ in parallel plate) and shear stress are averaged across the entire sample. These measured stresses do not, therefore, reflect the representative material response of each material element in the sample, because the force transducers are reporting an average -- an average that is non-trivially influenced by the inhomogeneous local material behavior.  

By contrast, the optical intensity pattern appears homogeneously throughout the sample at every timestep in a cone-and-plate geometry (Fig. \ref{fig:Fig5}d), and the measured bulk stresses (the first normal stress difference, $N_1$ and the shear stress) reflect the response of a representative material element in the sample (Fig. \ref{fig:Fig5}c). Moreover, no edge instabilities or secondary flows are visible - providing (to our knowledge) the first independent optical evidence that orientation and stretching occur in exponential shearing flows at high strain amplitudes, and are correlated with the transient stress growth observed by many prior studies.\cite{zuelle1987deformation,neergaard2000exponential,venerus2000exponential,kwan2001experimental,suneel2003characterisation,wagner2005exponential,kroo2025unifying} This is significant because there has been controversy regarding if this class of flows is a "strong flow" - capable of orienting and stretching molecules (which this evidence strongly supports).  

However, because we have simultaneous data for the first normal stress difference, the shear stress and an optical birefringence response of the material -- these simultaneous data streams can be combined together to infer additional information about the transient behavior of the sample. 

\subsection{Stress-Optic Projection onto the Principal Axis at various strengths in Exponential Shear Flows}

These three, time-evolving independent measurements ($N_1$, $\sigma_{yx}$ and $\Delta n_{\textrm{apparent}}$) can be used quantitatively to investigate the stress-optic relationship of materials in response to different effective extensional strain rates in a $0.3$ wt$\%$ Polyisobutylene solution in a transient shear flow, to investigate how the sample changes in time. 

According to prior theory and experiments\cite{kuhn1942beziehungen}, the stress-optic relationship in elastic materials should be independent of rate, reporting only the instantaneous stress in the material. \citet{philippoff1956flow} and \citet{lodge1955variation} described how the same is true in viscoelastic fluids (in the former case, a $15$ wt$\%$ Polyisobutylene solution) and follows the same scaling principles as elastic solids such as rubbers -- which had been extensively studied earlier by \citet{kuhn1942beziehungen} in 1942. Here we extend these ideas to investigate the stress-optical response of polymer molecules in exponential shear flow, considering the possibility that transient signatures of collective/partially-synchronized molecular tumbling may emerge in these strong, unsteady flow regimes. Previous single-molecule experiments and molecular simulations have demonstrated the importance of chain tumbling in shear flows and suggested its role in transient stress relaxation and molecular reorientation \cite{neergaard2002dynamics,schroeder2005characteristic,masubuchi2018stress}. In exponential shear, however, the rapidly increasing shear rate may sustain significant tension along individual chain segments even as molecules tumble and fold \cite{kwan2001experimental}, making it a particularly interesting/non-trivial example of transient shear in the study of polymer solutions.

Because the imaging and illumination within the sample is approximately telecentric and aligned axially (based on our ray tracing studies in Fig. \ref{fig:Fig2}i), the optical system is sampling a projection relative to the direction of principal tensile stress in the shear plane ($\theta$) (Fig \ref{fig:Fig4}b). Namely, we are directly measuring: 
\begin{equation}
    \Delta n_{\textrm{apparent}} = C (\sigma_{xx}-\sigma_{zz}) = C (N_1+N_2) 
    \label{eq:rawSignal}
\end{equation}
where $N_1$ and $N_2$ are the first and second normal stress differences and the extra stress tensor is given by:
\begin{equation}
     \boldsymbol{\sigma}
=
\begin{pmatrix}
N_1+N_2&\sigma_{yx}&0\\
\sigma_{yx}&N_2&0\\
0&0&0
\end{pmatrix}.
\end{equation}

The angle $\theta(t)$ evolves in time in a shear flow, but can be inferred directly from the measured normal and shear stresses in the material. Specifically, $\theta$ is given by:
\begin{equation}
    \theta \equiv \frac{1}{2} \cot^{-1}\left(\frac{N_1}{2 \sigma_{yx}}\right),
    \label{eq:theta}
\end{equation}
where $N_1$ is the first normal stress difference and $\sigma_{yx}$ is the shear stress.

The total principal stress difference in the shear plane is
given by $\Delta\sigma=\sqrt{N_1^2+4\sigma_{yx}^2}$,
such that $N_1=\Delta\sigma\cos(2\theta)$.
Writing the stress-optic law in the principal stress
coordinate system, $\Delta n=C\Delta\sigma$, and
substituting into Eq.~\eqref{eq:rawSignal}, we obtain
\begin{equation}
    \Delta n_{\mathrm{apparent}}
    = \Delta n\cos(2\theta)+CN_2.
    \label{eq:projection}
\end{equation}

Using the time-evolving data from the rheometer to measure the stresses ($\sigma_{xy}(t)$ and $N_1(t)$) we can rotate the measured optical signal $\Delta n_{\textrm{apparent}}$ to the direction $\theta$ associated with the principal tensile stress in the shear plane. This is commonly also the principal angle of the conformation tensor\cite{bird1987dynamics}, collinear with the ensemble average of the molecular backbone angle. 

\begin{equation}
    |\Delta n|
    =
    \frac{|\Delta n_{\mathrm{apparent}}|}
    {|\cos(2\theta)|}
    \frac{|N_1|}{|N_1+N_2|}
    \label{eq:N2Notneglected}
\end{equation}

Substituting Eq.~\eqref{eq:theta} into
Eq.~\eqref{eq:N2Notneglected}, we obtain the magnitude
of the principal birefringence, accounting for the
time-varying orientation of the principal stress axes
during transient flow,
\begin{equation}
    |\Delta n|
    =
    |\Delta n_{\mathrm{apparent}}|
    \frac{\sqrt{N_1^2+4\sigma_{yx}^2}}
    {|N_1+N_2|}.
    \label{eq:principalBirefringence}
\end{equation}

If $|N_2|\ll|N_1|$, this expression simplifies to
\begin{equation}
    |\Delta n|
    \simeq
    \frac{|\Delta n_{\mathrm{apparent}}|}
    {|\cos(2\theta)|}.
    \label{eq:apparent}
\end{equation}

To account for the contribution of the second normal
stress difference (which we cannot directly access from cone and plate rheometry), we additionally consider the
low-shear-rate prediction of the Doi--Edwards theory\cite{doi1988theory}
for entangled polymer solutions under the independent
alignment approximation, for which
$N_2/N_1=-2/7$. Assuming this ratio remains constant
throughout the transient deformation,
Eq.~\eqref{eq:N2Notneglected} is scaled by a constant prefactor,
\begin{equation}
    |\Delta n|
    =
    \frac{7}{5}
    \frac{|\Delta n_{\mathrm{apparent}}|}
    {|\cos(2\theta)|}.
    \label{eq:DoiEdwardsCorrection}
\end{equation}
This approximation enables the reconstruction of the
principal birefringence using simultaneous measurements
of $N_1(t)$ and $\sigma_{yx}(t)$ obtained from the
ARES-G2 rheometer. This is only feasible because these force measurements - and the optical signal - are all instantaneous and simultaneously collected on a separated motor transducer rheometer using a cone-and-plate geometry. 

\begin{figure*}[t!]
    \centering
    \includegraphics[width=1\linewidth]{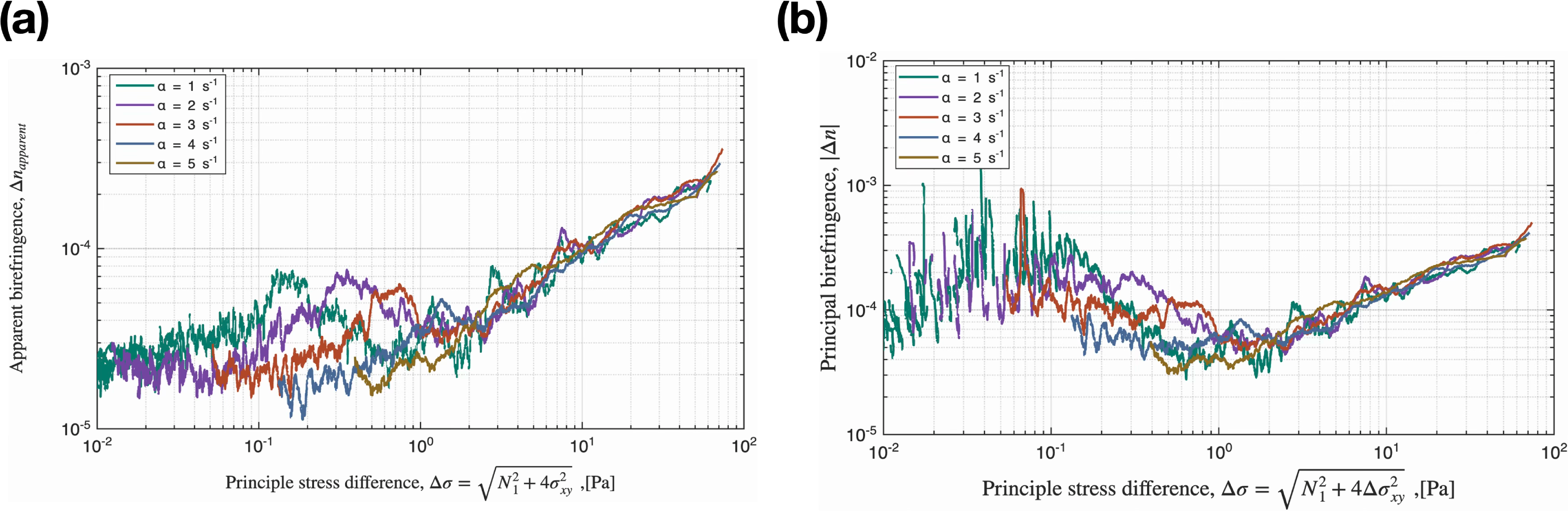}
    \caption{\textbf{Stress optic calibration curve for semi-dilute PIB solution} Rheo-optical response of the polymer solution was recorded in response to varying Hencky strain rates. The birefringence ($\Delta{n_{apparent}}$) was extracted from the still frames recorded on the high speed camera (details in methodology) and plotted against the principal stress difference obtained from the rheometer. (a) At lower principal stress difference $(\Delta{\sigma})$, the measured  birefringence $(\Delta{n_{apparent}})$ seems to be noisy which can be attributed to the noise limit on the rheometer and extinction ratio of the optical system, shown in figure 4~\ref{fig:Fig4}. However, once the material response exits the instrument's lower noise limit,  the birefringence $(\Delta{n_{apparent}})$ for different Hencky strain rates seems have orientation effects linked to the characteristic angle $(\theta)$ and rotation of the polymer coils introduced in the shear profile. Interestingly these orientation effects diminish and the $(\Delta{n_{apparent}})$ and $(\Delta{\sigma})$ curves for different Hencky strain rates collapse on a single curve. (b) The principal birefringence $(|\Delta{n}|)$ is obtained by rotating the observed birefringence $(\Delta{n_{apparent}})$ onto the total  principal stress direction in the shear plane. The angle of rotation $(\theta)$ is obtained from the forces recorded from the rheometer for different effective Hencky strain rates. This projection appears to substantially remove the apparent rate dependence at early times (as expected), however, an unexpected non-monotonic feature below a principal stresses of 1 Pa is still evident in our experimental data data, which requires further investigations and may indicate possible effects arising from transient molecular dynamics (tumbling, etc.).}
    \label{fig:Fig6}
\end{figure*}

To demonstrate this quantitative approach to the stress-optic relationship, Fig. \ref{fig:Fig6}a shows the measured apparent birefringence ($\Delta n_{\textrm{apparent}}$ without any angular corrections, plotted versus the total principal stress difference). This was performed at different constant $\alpha$ values for the waveform given by Eq. \ref{eq:ES}. At large strains, the material responses all collapse onto a single curve. However, at short times and small strains, there appears to be strain rate-dependence in this relationship between the apparent birefringence and the total principal stress.  

However, using the projection approach outlined in this section, we rotate the optical response to be collinear with the axis of the principal tensile stress in the material. This is shown in Fig. \ref{fig:Fig6}b, where Eq. \ref{eq:DoiEdwardsCorrection} is used to project the optical response along the direction of the principal tensile stress. Using this method, the rate-dependence of the material is significantly collapsed, and the response appears approximately independent of the flow strength. We do need to use the assumption that the second normal stress difference is proportional to the (measured) first normal stress difference in this analysis. Noise dominates the response at early times when the normal and shear stresses are near or below the resolution of the instrument. When the total principal stress is under $\approx 1$ Pa, we observed an unexpected feature in the stress-optical response of the material. These effective rates of $\alpha = 1,2,3,4,5 $ s$^{-1}$ correspond with Weissenberg numbers between 0.71 and 3.55 for this polymer solution (with a viscosity-weighted average relaxation time of $\tau = 0.71$ s\cite{peng2026meows}). We note the possibility that the observed non-monotonic and rate-independent early-time feature in Fig. \ref{fig:Fig6}b could feasibly be reflective of collective molecular tumbling at a particular stress. This hypothesis requires further investigation, but seems feasible given the effectively unsteady rate of these planar-extension mimicking shear flows.    

\section*{Methods}

\subsection*{Optical Design and Alignment}
The optical system design is based on a nominally telecentric, reflection configuration, transmission imaging, bright field system. The core of the optical train is a pseudo 4-f system, which is configured with twice the focal length on the object side of the stop plane than on the image side of the stop plane resulting in 2x de-magnification. In order to enable integrated, reflection mode illumination, a beam splitter was added on the object side of the stop plane. The illumination uses a spatially filtered halogen, laser, or led source which is collimated (to ensure high polarization extinction ratios), polarized, and focused down to a point at the back focal plane of the object side lens assembly. This is effectively configured so that the optical path length from the object side lens assembly to the stop plane is equal to that from the object-side lens assembly to the focus of the illumination system. The associated linear polarizer on the imaging-side was placed just after the image side lens assembly so that the zero-order mode of the imaging system would be collimated while passing through the analyzer to help improve the extinction ratio. The last stage of the optical system design required meeting both the mechanical requirements of the rheometer and the optical requirements of the imaging system. A SMT rheometer, fitted with a cone and plate attachment has a rotating base plate which is connected to a drive motor and a top mounted transducer attachment - which is the cone - attached to the force transducer that remains nominally stationary. To enable bright field imaging of the fluid sample, the typical base plate was replaced with a 1-inch planar mirror mounted to a custom tip-tilt base. The transducer cone attachment was replaced with a custom assembly, which used the transducer mount to hold a turning mirror. The turning mirror coupled the optical imaging system into the rotational axis of the rheometer and turned the optical beam so that it traveled down through the transparent, 1 inch diameter cone. For certain experiments we used a flat glass plane in place of the cone to observe parallel plate induced structural changes while other experiments used a 1 degree or 5 degree axicon. 

The alignment process for this optical system consisted of both geometric alignment and polarization alignment. The tip-tilt base plate stage was used to align the base mirror with the rotational axis of the motor to within 0.01 degrees - verified by reflecting a HeNe beam off of the base plate while the base rotated. The turning mirror and placement of the optical imaging system were adjusted so that the fluid sample was in focus and the imaging system could see the full field of view. The quality of the alignment between the sample and imaging system was verified by closing the stop plane and ensuring that the reflected beam from the system, with no fluid present, was focused at the center of the stop plane. Additionally, the small level of variation in telecentricity induced by the conical glass top interface, when a fluid was present, was partially compensated for by moving the object side lens assembly closer to the stop plane. The polarizer on the illumination train was then rotated to maximize the extinction ratio. During later analysis it was found that the linear polarization of the illumination beam, when reflected off of the beam splitter, changed to a slightly elliptically polarized beam. This effect has been observed and characterized in literature~\cite{chen2018removing}. The shift of the illumination from linear to elliptical polarization resulted in a change in the observed pattern from a typical maltese cross with four fold rotational symmetry, to a pattern with only two fold rotational symmetry. Fundamentally this was a result of two quadrants of the birefringent pattern phase shifting the polarization back to linear polarization while the other two quadrants further advanced the phase offset - moving the beam to be more elliptically polarized. Further details are included in the appendix ~\ref{sec:parasitic_interference}.

\subsection*{Particle Migration}
To study the effect of particle migration, a colloidal suspension of $0.5wt\%$, 20$\mu{m}$ latex coated polystyrene(PS) micro particles were dispersed in a Newtonian fluid comprising of 3:1 ratio by weight of glycerol and water. 20$\mu{m}$ PS micro particles obtained from Sigma Aldrich was used and, the colloidal suspension was carefully dispersed using serial dilution to control the concentration of PS micro particles. The colloidal suspension was loaded onto the mirror, which served as the rotating bottom plate in our reflection-mode rheo-optical setup. In the case of a parallel plate geometry, the top plate was a flat optical window and a conical transparent lens (axicon) for a cone-and-plate geometry. The flow protocol for the experiment was loaded using the TRIOS software, which is native ARES G2 rheometer interface used to apply arbitrary strain histories on material samples. For the parallel plate, the gap height was set to 500$\mu{m}$ and the a $5^{\circ}$ transparent conical lens was used for the cone-and-plate trial. The deformation imposed on the suspension was a steady shear of 500$s^{-1}$, with 2 seconds given as the equilibration time and 180 seconds of steady sensing. During the deformation, images of the colloidal suspension were captured using a Vision Research Phantom high speed KT1640 color camera. The acquisition rate for the images was 100fps for the particle tracking study and they were converted to grayscale images for analysis. Due to the particle concentration, the 3D distributions of the particles, and the displacement of particles due to the higher shear rate, it was difficult to use traditional particle tracking velocimetry or particle image velocimetry for quantifying the radial particle migration. Thus a custom python-based image analysis pipeline was developed for the quantification of the radial migration via a combination of both of these techniques. Since the particles appear darker in comparison to local background brightness, the original grayscale frames were compared to the background and the mean particle-associated optical contrast was quantified. The observable sample area  was divided into concentric annuli of normalized radial width by mapping the center of rotation of the images and the mean radial propagation was investigated by $v_{feature}=dr_{feature}/dt$, where $v_{feature}$ is radial velocity and $dr_{feature}$ change in radial position, and $r_{feature}$ is the distance from the sample's optical center. 


\bibliographystyle{unsrtnat}
\bibliography{bibliography}

\section{Acknowledgments}
The coauthors acknowledge the Kroo group members for valuable group discussion on this project. LK, SSKG and GKH thank Alina Latshaw, William Hoffman and Kevin Whitcomb for their assistance and atypically fast turn-around times regarding parts necessary for this instrument development project. LK, GKH and SSKG would also like to thank Kyle Gilroy and Andy Kubit of Vision Research / AMTEK for an extended loan of their KT1640 highspeed camera, which enabled this work.  

LK would like to acknowledge the PIB Boger fluid used in this study was leftover sample from a prior collaboration with the Non-Newtonian Fluids lab at MIT (Prof. Gareth McKinley) on the PocketCaBER project (\citet{peng2026pocketcaber}; its composition and properties are described in more detail there). It was originally made in collaboration with Dr. Eugene Pashkovski from Lubrizol Corp. and Dr. Rishabh More. 

\section{Author Contributions}
LK conceptualized the project. LK, SSKG and GKH designed and built the instrument. SSKG performed the experiments and analyzed the data. SSKG, LK, and GKH wrote and edited the manuscript.
\clearpage
\newpage,    
\subsection*{Appendix}

\subsection{Interference between sample-induced and parasitic polarization}
\label{sec:parasitic_interference}
\begin{figure}
    \centering
    \includegraphics[width=0.5\linewidth]{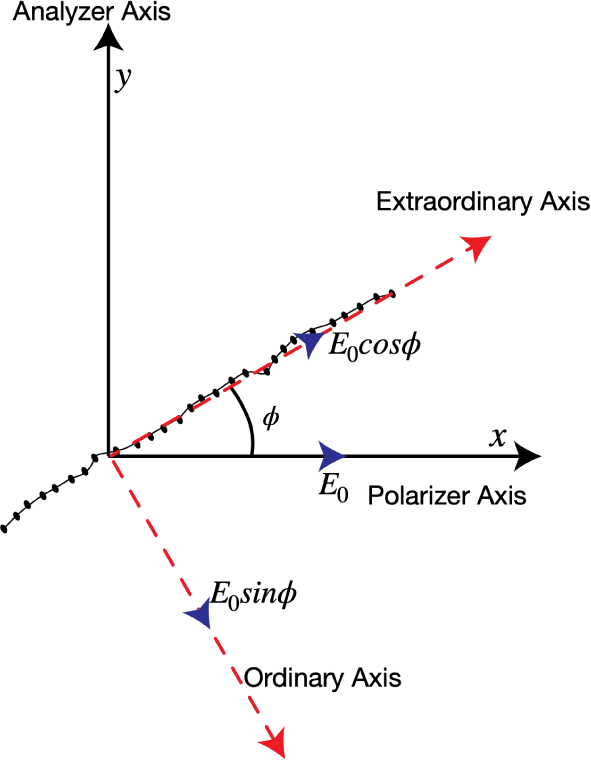}
    \caption{\textbf{Illustrative representation of a birefringent optical element with respect to polarizer and analyzer axes} \textcolor{red}{need to fill out the description}}
    \label{fig:placeholder}
\end{figure}

\paragraph{Sample Jones matrix.}
Consider an ideal birefringent sample between an input polarizer oriented along the
laboratory $x$-axis and a crossed analyzer oriented along the $y$-axis.
Let $\phi$ denote the angle between the extraordinary optical axis of the
sample and the $x$-axis. Assuming an electric field $E_0$, incident on the input polarizer, the incident Jones vector, defined after the input
polarizer, and the analyzer matrix are
\begin{equation}
\mathbf{E}_{\mathrm{in}}=E_0\begin{bmatrix}1\\0\end{bmatrix},
\qquad
\mathbf{P}_y=\begin{bmatrix}0&0\\0&1\end{bmatrix},
\label{eq:pi_input}
\end{equation}
where $E_0$ is taken to be real and positive. With the negative exponential
phase convention, the accumulated phases along the extraordinary and ordinary
axes are
\begin{equation}
\psi_e=\frac{2\pi n_e L}{\lambda},\qquad
\psi_o=\frac{2\pi n_o L}{\lambda},
\end{equation}
where $L$ is the total propagation length in the sample and $\lambda$ is the
vacuum wavelength. The relative retardation and mean phase are
\begin{equation}
\delta=\psi_e-\psi_o=\frac{2\pi\Delta n L}{\lambda},
\qquad \bar{\psi}=\frac{\psi_e+\psi_o}{2},
\label{eq:pi_retardance}
\end{equation}
with $\Delta n=n_e-n_o$. For single-pass transmission $L=d$; for an ideal
normal-incidence reciprocal reflection-mode double pass with a polarization-independent
return mirror, $L=2d$, where $d$ is the local sample thickness. Thus,
$\delta=4\pi d\Delta n/\lambda$ in the ideal double-pass model.

The rotation matrix and the local birefringent sample matrix are:
\begin{equation}
\mathbf{R}(\phi)=\begin{bmatrix}\cos\phi&-\sin\phi\\
\sin\phi&\cos\phi\end{bmatrix},\qquad
\mathbf{D}=\begin{bmatrix}e^{-i\psi_e}&0\\0&e^{-i\psi_o}\end{bmatrix}.
\end{equation}
Rotating into the principal-axis of the birefringent sample , applying the phase delays, and rotating back yields
\begin{align}
\mathbf{E}_{\mathrm{loc}}&=\mathbf{R}(-\phi)\mathbf{E}_{\mathrm{in}}
=E_0\begin{bmatrix}\cos\phi\\-\sin\phi\end{bmatrix},\\
\mathbf{E}'_{\mathrm{loc}}&=\mathbf{D}\mathbf{E}_{\mathrm{loc}}
=E_0\begin{bmatrix}\cos\phi\,e^{-i\psi_e}\\-\sin\phi\,e^{-i\psi_o}\end{bmatrix},\\
\mathbf{E}_{\mathrm{out}}&=\mathbf{R}(\phi)\mathbf{E}'_{\mathrm{loc}}
=\mathbf{J}_{sample}\mathbf{E}_{\mathrm{in}},
\end{align}
where the sample Jones matrix is
\begin{align}
\mathbf{J}_{sample}&=\mathbf{R}(\phi)\mathbf{D}\mathbf{R}(-\phi)\notag\\
&=\begin{bmatrix}
c^2e^{-i\psi_e}+s^2e^{-i\psi_o}&cs(e^{-i\psi_e}-e^{-i\psi_o})\\
cs(e^{-i\psi_e}-e^{-i\psi_o})&s^2e^{-i\psi_e}+c^2e^{-i\psi_o}
\end{bmatrix},
\end{align}
with $c=\cos\phi$ and $s=\sin\phi$. Using
$\psi_e=\bar{\psi}+\delta/2$ and $\psi_o=\bar{\psi}-\delta/2$, and defining
$C_\delta=\cos(\delta/2)$ and $S_\delta=\sin(\delta/2)$, gives the following.
\begin{equation}
\mathbf{J}_{sample}=e^{-i\bar{\psi}}\begin{bmatrix}
C_\delta-iS_\delta\cos(2\phi)&-iS_\delta\sin(2\phi)\\
-iS_\delta\sin(2\phi)&C_\delta+iS_\delta\cos(2\phi)
\end{bmatrix}.
\label{eq:pi_sample_jones}
\end{equation}

\paragraph{Ideal sample-induced field.}
The projection onto the crossed analyzer gives:
\begin{align}
\mathbf{E}_{sample}&=\mathbf{P}_y\mathbf{J}_{sample}\mathbf{E}_{\mathrm{in}}\notag\\
&=E_0e^{-i\bar{\psi}}\begin{bmatrix}0\\-i\sin(\delta/2)\sin(2\phi)\end{bmatrix}
=\begin{bmatrix}0\\b\sin(2\phi)\end{bmatrix},
\label{eq:pi_sample_field}
\end{align}
where the sample-induced complex field coefficient is
\begin{equation}
b=-iE_0e^{-i\bar{\psi}}\sin(\delta/2)
=E_0\sin(\delta/2)e^{-i(\bar{\psi}+\pi/2)}.
\label{eq:pi_b}
\end{equation}
For weak positive retardation, $b=|b|e^{-i\beta}$ with $|b|=E_0\sin(\delta/2)$ and $\beta=\bar{\psi}+\pi/2$.

\paragraph{Parasitic polarization field from Beam Splitter}
Let $a=|a|e^{-i\alpha}$ denote the complex baseline field transmitted by the
analyzer at zero sample retardation, with the same optical path and phase
reference as the sample field. Assuming that this leakage field is spatially uniform 
and that the sample-induced field retains its ideal angular dependence. 
The total electric field transmitted by the analyzer would be an interference between the parasitic field and the sample contributed field resulting in:
\begin{equation}
\mathbf{E}_{total}=E_{parasitic field}+E_{sample}
\end{equation}
The total detected Jones vector
\begin{equation}
\mathbf{E}_{\mathrm{total}}=\begin{bmatrix}0\\a+b\sin(2\phi)\end{bmatrix}.
\label{eq:pi_superposition}
\end{equation}
For mutually coherent fields in the same detected polarization and spatial
mode, the intensity is
\begin{align}
I_{\mathrm{det}}&=\mathbf{E}_{\mathrm{det}}^\dagger\mathbf{E}_{\mathrm{det}}\notag\\
&=(a^*+b^*\sin(2\phi))(a+b\sin(2\phi))\notag\\
&=|a|^2+(a^*b+ab^*)\sin(2\phi)+|b|^2\sin^2(2\phi).
\end{align}
Defining $\chi=\beta-\alpha$, the two cross terms give
\begin{align}
a^*b+ab^*&=|a||b|\left(e^{-i\chi}+e^{i\chi}\right)\notag\\
&=2|a||b|\cos\chi.
\end{align}
The resulting intensity is
\begin{equation}
\boxed{I_{\mathrm{det}}=|a|^2+2|a||b|\cos\chi\sin(2\phi)
+|b|^2\sin^2(2\phi).}
\label{eq:pi_intensity}
\end{equation}
For the ideal sample coefficient and positive weak retardation this becomes
\begin{align}
I_{\mathrm{det}}={}&|a|^2
+2|a|E_0\sin(\delta/2)\cos\chi\sin(2\phi)\notag\\
&+E_0^2\sin^2(\delta/2)\sin^2(2\phi).
\label{eq:pi_intensity_delta}
\end{align}
The interference of these two field is dependent on the magnitude of the coherent fields and their relative phase.

\end{document}